\documentclass[10pt,a4paper,twocolumn]{article}
\usepackage[utf8]{inputenc}
\usepackage[T1]{fontenc}
\usepackage[a4paper,margin=0.7in,columnsep=0.25in]{geometry}
\usepackage{times}
\usepackage{hyperref}
\usepackage{microtype}
\usepackage{titlesec}
\usepackage{pdflscape}
\usepackage{array}
\usepackage{booktabs}
\usepackage{tikz}
\usetikzlibrary{shapes.geometric, arrows.meta, positioning, fit, backgrounds, shadows}
\usepackage{algorithm}
\usepackage{algpseudocode}
\usepackage{amsmath}
\usepackage{graphicx}
\graphicspath{{figures/}}
\usepackage{listings}
\usepackage{xcolor}
\usepackage{natbib}
\setcitestyle{authoryear,round}
\titleformat{\section}{\normalfont\large\bfseries}{\thesection}{0.7em}{}
\titleformat{\subsection}{\normalfont\normalsize\bfseries}{\thesubsection}{0.7em}{}
\titleformat{\subsubsection}{\normalfont\normalsize\itshape}{\thesubsubsection}{0.7em}{}
\hypersetup{colorlinks=true,linkcolor=black,citecolor=black,filecolor=black,urlcolor=blue,pdftitle={OUKD: A Reproducible Framework and Web Corpus for Higher Education - Draft}}

\begin{document}
\twocolumn[{
\begin{center}
  {\LARGE\bfseries OUKD: A Reproducible Framework and Web Corpus for Higher Education\par}
\end{center}

\begin{center}
{\large Obed D. A. Forkuo\textsuperscript{1}\textsuperscript{*}\par}
\vspace{0.3em}
{\small \textsuperscript{1} Kwame Nkrumah University of Science and Technology, Kumasi, Ghana\par}
{\small \textsuperscript{*} \texttt{fork.obed@gmail.com}\par}
\end{center}

\begin{abstract}
Higher-education websites contain institutional information that is difficult to reuse systematically because it is distributed across heterogeneous sources. The Open University Knowledge Dataset (OUKD) provides a seed-driven acquisition and processing framework and an empirical corpus derived from Ghanaian higher-education websites. Browser-assisted crawling, HTML extraction, table preservation and exact-text deduplication produced 149,457 unique documents containing 59,761,243 words from 217,425 eligible HTML inventory rows. Source references, hashes and audit records support traceability. The retained-source yield was 97.64\%, indicating operational feasibility rather than comprehensive coverage or validated extraction accuracy. The corpus supports documentary analysis and institutional information retrieval, subject to access and redistribution conditions. Independent reproduction and extraction-quality assessment remain outstanding.
\end{abstract}

\par\addvspace{0.65\baselineskip}
\par
\par\vbox to 14pt{\vfil}
}]

\section{Introduction}
Higher-education institutions publish programme descriptions, admission requirements, policies and research information across central websites, departmental subdomains and downloadable documents. Unlike harmonised statistical registers, these resources provide detailed documentary material but vary in structure, terminology and accessibility. Public availability therefore does not imply readiness for computational reuse.

OUKD aims to develop and empirically evaluate a reproducible seed-driven framework for collecting and processing institutional web content. Ghana provides the evaluation setting rather than a geographical constraint on the framework. The evaluated implementation processes HTML text and tables, preserving source references and processing decisions. Its output is a document corpus, not a validated register of institutional facts. Potential uses include institutional information retrieval, documentary analysis and preparation of structured educational resources.

\section{Related Work}
Higher-education data resources address fragmented institutional information through modelling, integration and governance \citep{rodriguez2021open,vanschalkwyk2016viscous,samuelson2019integration}. The European Tertiary Education Register (ETER) harmonises institutional statistics using explicit inclusion criteria, identifiers and quality controls \citep{lepori2023eter}. Course-catalogue datasets likewise transform institutional content into structured records \citep{aldabet2026coursecatalog,pardos2020universitymap}. OUKD instead addresses upstream acquisition of heterogeneous institutional web documents, retaining their provenance without harmonising institutional indicators.

Seed-driven crawling establishes an explicit starting perimeter but cannot guarantee complete coverage because discovery depends on navigation, access restrictions and collection rules. C4 and FineWeb demonstrate how source selection, filtering and deduplication shape web corpora \citep{dodge2021documenting,penedo2024fineweb}; web-archive research emphasises recording crawl provenance and omissions \citep{maemura2018crawls}. OUKD applies these principles to a bounded institutional collection.

Web extraction methods include structural heuristics, wrappers and learned approaches \citep{ferrara2014web}. Comparative evaluations show that extraction performance varies by page genre and language \citep{bevendorff2023extraction,bournonville2025multilingual,foley2026wcxb}. Consequently, successful retrieval or processing cannot establish extraction accuracy. OUKD processes HTML text and tables, excludes non-HTML formats from the evaluated pipeline and performs exact rather than semantic deduplication.

Dataset quality requires attention to coverage, accuracy, consistency and traceability \citep{daraio2020quality,hurtadobodell2022corpusquality}. FAIR principles, dataset datasheets and reproducibility guidance emphasise documented inputs, processing decisions, access conditions and software versions \citep{wilkinson2016fair,gebru2021datasheets,pineau2021reproducibility}. Because web content changes, reproducing an acquisition procedure differs from reconstructing an identical snapshot. OUKD integrates these established principles in a seed-driven higher-education corpus workflow, rather than claiming novelty for individual crawling or extraction methods.

\section{Methodology}
\subsubsection{Discovery and acquisition}
The workflow separates discovery, acquisition, cataloguing, corpus construction and 
release generation so that offline processing can be repeated without repeating live 
acquisition. The seed CSV contains 46 Ghanaian institutional entries.

Passive SubdomainX enumeration identifies candidate hosts within each institutional 
domain. Brute-force and recursive enumeration are disabled. Asynchronous HTTP checks 
prefer HTTPS, allow two attempts with a 15-second timeout and use up to 100 concurrent 
checks. Any response indicates responsiveness rather than usable content. Redirects are 
followed and certificate verification is disabled during discovery. Canonical host 
identities merge root and www aliases; discovered entry URLs and progress are persisted 
for resumption.

Lightpanda, controlled through Playwright's Chrome DevTools Protocol client, retrieves 
browser-derived HTML and follows links within the same canonical host. Images, fonts, 
media and stylesheets are blocked. Non-HTML resources are skipped in this scope. URL 
identity removes fragments, default ports and tracking parameters, sorts query 
parameters and ignores  scheme differences. Trap filters address recursive paths, 
calendar variants and  selected host-specific patterns. These rules can omit legitimate 
resources. Per-host  checkpoints retain queued, seen and failed URLs, saved counts and 
completion status;  retries, cooldowns and process locking support interrupted runs. 
Monitoring records acquisition outcomes and outstanding queues.

\subsubsection{Inventory and extraction}
The catalogue scans retained files, maps hosts to institutions and resolves source URLs from crawl metadata where possible. It records paths, types, sizes, institutional identifiers, URL-resolution status, SHA-256 hashes, duplicate references and errors. Matching file hashes identify exact file duplicates.

BeautifulSoup processes HTML, HTM and XHTML inputs offline. Comments, scripts, styles, navigation, footers, form controls and selected hidden or clutter elements are removed. Main elements, conventional content identifiers and article elements are considered in priority order. Body fallback and multiple selected regions are flagged. The renderer preserves block and list boundaries, normalises whitespace and records titles and detected encoding.

Tables retain captions, row indices, cell text and types, spans, scope and header references. Simple tables become delimited text; complex tables retain HTML representations. Missing explicit headers trigger review flags. The extractor does not infer absent semantic relationships.

Error pages, empty results, placeholders and authentication prompts are assessed alongside signals of substantive content. Ambiguous pages may be retained with review flags. Audit records contain decisions, evidence, source references and excerpts; exceptions are logged separately. These heuristics are not validated classifiers.

SHA-256 hashes of whitespace-normalised extracted text identify exact duplicates. Matching records are merged while retaining source references; the first source supplies top-level institutional metadata. The JSONL corpus records document identifiers, institutional and host metadata, URLs, paths, titles, text, encoding, tables, extraction selections, word and character counts, hashes, source references and flags. The release builder serialises records to Zstandard-compressed Parquet and produces a CSV preview.

\subsubsection{Evaluation}
For eligible HTML inventory rows $N$, processing exceptions $E$, exclusions $X$ and merged duplicates $D$, processing success is $(N-E)/N$, retained-source yield is $(N-E-X)/N$ and the expected unique document count is $N-E-X-D$. These measures describe recorded processing outcomes rather than extraction fidelity or discovery recall. Institutional and host representation require verified denominators and source-level aggregation.

Extraction assessment would require stratified reference annotations covering page genres, tables, fallback decisions and exclusions. Procedural reproduction requires documented seeds, code, dependencies and configuration; snapshot reconstruction additionally requires preserved inputs and comparison of hashes, provenance, tables and decisions. Neither assessment has been independently completed. Public availability does not establish redistribution permission; crawl-policy documentation, privacy assessment and rights clearance remain necessary.

\section{Results}
The final available monitoring snapshot, dated 2 November 2026 at 03:13 UTC, recorded 213,471 saved items and 5,097 queued URLs across three unfinished hosts. The subsequent inventory contained 219,417 rows, including 1,992 non-HTML files. Differences between monitoring and inventory counts remain unreconciled; neither count establishes comprehensive coverage.

Of 217,425 eligible HTML rows, 149,457 became unique documents, 62,843 were merged as exact normalised-text duplicates and 5,125 were excluded. No processing exceptions were logged. The retained-source yield was 97.64\%, and deduplication reduced the retained set by 29.60\%. Exclusions comprised 2,482 failed pages, 2,000 empty-text records, 603 empty-results records and 40 placeholders.

The corpus contains 59,761,243 words, averaging approximately 400 per document. The observed JSONL corpus, inventory and audit occupy approximately 1.03 GB, 59.27 MB and 182.04 MB respectively. The summary records 45 named institutional labels and one unknown category, with 35 documents lacking first-source institutional attribution. The largest groups are University of Cape Coast (41,348), University of Ghana (27,558), Kwame Nkrumah University of Science and Technology (12,838) and University of Education, Winneba (12,639). These counts describe first-source attribution rather than verified institutional coverage.

Review events identify conditions requiring inspection, not measured defects. Retained 
HTML, hashes, inventory and audit records support traceability, but reference 
annotations, independent reproduction and controlled reconstruction results are 
unavailable.

\section{Discussion and Conclusion}
The Ghanaian evaluation demonstrates operational feasibility: 149,457 unique documents 
containing 59.76 million words were produced, with a retained-source yield of 97.64\%. 
This yield measures eligible HTML entries contributing text, not discovery recall or 
extraction accuracy. Exact normalised-text deduplication merged 62,843 records while 
preserving source references; near duplicates and contextual differences remain 
possible. Audit flags support subsequent review but are not validated error labels.

Unlike harmonised institutional registers such as ETER, OUKD preserves documentary 
material for retrieval and analysis. Its institutional seed perimeter distinguishes it 
from general web corpora without establishing comparative superiority. The University 
of Cape Coast and University of Ghana account for approximately 46\% of unique 
documents, and the four largest groups account for 63\%. This concentration reflects 
observed acquisition and first-source attribution rather than institutional knowledge 
production. Comparative applications should consider institution-level stratification 
and all-source attribution.

Preserved inventories, hashes and audit records support inspection and procedural 
reproduction, but independent execution and controlled snapshot reconstruction remain 
unverified. Changing websites and host-specific rules constrain reproducibility and 
transferability. Outstanding queues, incomplete discovery records, extraction 
heuristics and the exclusion of non-HTML formats limit coverage. No annotated 
extraction benchmark or controlled component comparison establishes accuracy or 
efficiency advantages \citep{bevendorff2023extraction,hurtadobodell2022corpusquality}.

The corpus may support institutional retrieval, documentary analysis and downstream 
structured resources, but does not validate institutional facts or harmonise programme 
and fee records. Reuse requires documented access conditions and assessment of 
copyright and personal information; comprehensive rights clearance has not been 
established \citep{wilkinson2016fair,gebru2021datasheets}. Future work should reconcile 
acquisition records, evaluate stratified samples including tables and exclusions, test 
reconstruction using versioned inputs and configurations, and assess transferability to 
other institutional settings.

Overall, OUKD establishes the operational feasibility of constructing a traceable 
institutional web corpus from seed URLs, while leaving extraction fidelity, 
completeness and independent reproducibility to further evaluation.

\subsection*{Data Availability}
The November 2026 OUKD snapshot, version 1.0.0, has reserved Zenodo DOI \url{https://
doi.org/10.5281/zenodo.25306722}. Public access has not yet been verified. The 
implementation repository is \url{https://github.com/Owbird/
Open-University-Knowledge-Dataset}; public access also requires confirmation. Reuse is 
subject to documented access and redistribution conditions.

\bibliography{refs}
\end{document}